# From European AI Policy to Educational Practice: Challenges and Priorities for Generative AI in Greek Higher Education

*Katerina Psaroudaki, Paraskevi Fragopoulou*[1,2]

Institute of Computer Science, Foundation for Research and Technology - Hellas (FORTH)
100 Nikolaou Plastira Street, Vassilika Vouton, 70013 Heraklion, Crete, Greece

{kpsaroudak, fragopou}@ics.forth.gr

## Abstract

The rapid spread of generative artificial intelligence (GenAI) is transforming higher education, raising questions about educators’ pedagogical readiness, institutional governance, and the translation of AI policies into educational practice. This study explores the European and Greek regulatory and policy frameworks and examines their implications for educational practice. A complementary empirical investigation examines self-reported dimensions of AI literacy, pedagogical readiness, policy awareness, and changes in teaching and assessment among academic and teaching staff at Greek universities, with particular emphasis on critical AI literacy and equitable participation. A cross-sectional online survey conducted in July 2026 collected 208 responses, analyzed using descriptive statistics and a supplementary inductive qualitative analysis of responses to two open-ended questions. The analysis identifies the challenges involved in translating European regulatory requirements and policy guidance into institutional practices, particularly in areas such as AI literacy, academic integrity, and equitable access. The results reveal a substantial gap between educators’ perceived ability to critically evaluate AI-generated outputs (88.4%) and their readiness to guide students in responsible AI use (36.1%). Despite limited awareness of institutional and broader AI policies, most respondents reported having already adapted their teaching or assessment practices. These adaptations focused predominantly on safeguarding academic integrity, with less emphasis on developing students’ critical AI literacy, despite widespread recognition of its importance. Inequalities in access to AI tools and differences in students’ ability to use them were acknowledged as challenges but received relatively limited attention among institutional policy priorities. Qualitative findings highlighted organizational barriers, including heavy teaching workloads, large class sizes, and limited staffing and institutional resources. Taken together, the policy analysis and empirical findings highlight the challenges of aligning regulatory developments, institutional governance, and educators’ everyday practices. Translating AI policy into meaningful educational practice therefore constitutes not only a regulatory but also a pedagogical and organizational challenge. The study advocates a bidirectional approach in which institutional policies inform educational practice, while educators’ experiences and needs inform policy development and revision. Clear guidelines, targeted pedagogical training, assessment redesign, and adequate organizational support emerge as key priorities for fostering responsible, critical, and inclusive AI integration in higher education.

[1] Corresponding Author: fragopou@ics.forth.gr
[2] P. Fragopoulou is also with the Department of Electrical and Computer Engineering, Hellenic Mediterranean University

# 1 Introduction

The rapid spread of generative artificial intelligence (GenAI) is creating new opportunities and challenges for higher education. Tools that can generate text, process information, support problem-solving, and help create educational materials are increasingly being used in teaching, learning, and academic work.

This development is changing how students acquire and process knowledge, and the role of university educators, who are being called upon to reconsider their teaching approaches and assessment methods. However, integrating generative AI into education is not simply a technological issue. The ability of these tools to produce complete answers and academic assignments raises questions about students’ individual contributions, academic integrity, and the reliability of AI-generated information. At the same time, concerns have emerged about whether the regular use of these tools supports learning or may, under certain conditions, reduce students’ active cognitive engagement and independent critical thinking. These challenges highlight the need to reconsider educational objectives and assessment practices so that AI supports meaningful learning rather than merely making it easier to produce a final output (Xia et al., 2024; Weng et al., 2024). In this context, AI literacy, encompassing technical understanding, critical evaluation, and responsible use, has become essential for meaningful AI integration in education (Long and Magerko, 2020; Ng et al., 2021; Miao and Cukurova, 2024).

For university educators, this challenge is particularly complex. It is not enough for them to understand how generative AI tools work or to be able to evaluate their outputs. They must also be able to guide students in using these tools, design appropriate learning activities, and develop assessment methods that reflect students’ individual effort, understanding, and critical judgment. The distinction between technological familiarity and pedagogical readiness is therefore particularly important when examining how generative AI is integrated into education. At the same time, the responsible use of AI cannot be the sole responsibility of individual educators. It requires an institutional environment that provides clear guidance, appropriate support, and shared principles for its educational use.

At the European level, Regulation (EU) 2024/1689 on Artificial Intelligence (AI Act) establishes a common regulatory framework and recognizes the importance of developing AI literacy. In parallel, the Digital Education Action Plan 2021–2027 and the European Commission’s guidelines on the ethical use of AI and data in education highlight principles such as transparency, human autonomy, personal data protection, and responsible technology use (European Commission, 2020, 2022). These European initiatives provide a broader framework of rules and educational guidance, but they do not establish uniform procedures for university teaching and assessment. Translating them into specific rules for AI use, support practices, and educational procedures remains an important responsibility of national authorities and higher education institutions. International research highlights considerable differences in university policies and points out that the existence of institutional rules is not always accompanied by sufficient guidance on how to implement them (Parker et al., 2025). Similarly, Crompton et al. (2026) emphasize the need to combine clear policies, flexible guidelines, systematic training, and ongoing support for the university community.

In Greece, the development of the institutional framework for AI is linked to European regulatory developments and national initiatives aimed at implementing them. However, the existence of a general AI regulatory framework does not automatically mean that specific, commonly applicable guidelines are available for its use in university teaching and assessment. The need for institutional guidance is particularly important in areas such as the permitted use of generative AI in student assignments, disclosure of AI contributions, data protection, academic integrity, and ensuring equal learning opportunities. A central issue, therefore, is the transition from policy to educational practice. Establishing regulatory or ethical principles does not ensure that educators are aware of them, understand them, or can apply them in their everyday teaching decisions.

Similarly, changes in teaching and assessment may result from educators’ own initiatives, even when no specific institutional policy exists or when educators are unaware of such a policy. The relationship between institutional guidance and educational practice should therefore be examined from the perspectives of both policy implementation and the interaction between institutions and the educational community. This issue is closely related to the distinction between adapting existing educational practices and meaningfully integrating AI into teaching and learning.

Educational adaptations aimed at safeguarding academic integrity do not necessarily entail the systematic development of students’ critical AI literacy. Responsible AI integration must also address inequalities in students’ access to AI tools, their ability to use them effectively, and the educational benefits they derive from their use (Scheerder et al., 2017). Although international research increasingly addresses AI literacy, assessment reform, and institutional AI governance, empirical understanding of how these dimensions intersect in everyday educational practice remains limited.

This study addresses this gap by examining the self-reported perceptions and practices of academic and teaching staff in Greek higher education, contextualized within the evolving European and national regulatory and policy frameworks. Particular emphasis is placed on the relationship between perceived institutional AI policies and educational adaptations, as well as on the implications of these adaptations for academic integrity, critical AI literacy, and equitable participation.

Based on this aim, five research questions are formulated:

**RQ1.** How do university educators differ in their levels of self-reported familiarity with generative AI, perceived ability to critically evaluate its outputs, and readiness to guide students in its responsible use?

**RQ2.** What do university educators report knowing about institutional, national, and European policies on generative AI, and which institutional measures do they consider most important?

**RQ3.** How do reported changes in teaching and assessment differ depending on whether educators believe that an institutional policy on generative AI exists?

**RQ4.** What changes in teaching and assessment do educators report having implemented or planning to implement, and to what extent do these include activities involving the critical evaluation of AI-generated answers?

**RQ5.** What role do critical thinking, responsible AI use, and equal access play in the risks, challenges, and educational and institutional priorities identified by educators?

# 2 Theoretical Framework

## 2.1 From Familiarity to Critical AI Literacy

Regulation (EU) 2024/1689 defines AI literacy (Article 3, point 56) as the knowledge, skills, and understanding that enable people to use AI while being aware of its capabilities and risks. According to Long and Magerko (2020), AI literacy includes the ability to critically evaluate AI technologies, collaborate effectively with them, and use them as tools.

Ng et al. (2021) identify four main dimensions: knowing and understanding, using and applying, evaluating and creating, and ethics. These approaches show that AI literacy goes beyond familiarity with AI tools and also involves a critical understanding of how they work and the outputs they produce.This need becomes particularly important as generative AI becomes more widely used in education. Although these tools can support learning, excessive reliance on their answers may reduce learners’ individual effort and active participation. Vendrell and Johnston (2026) highlight this risk and suggest using AI as a tool that supports thinking rather than replacing it. In this context, they propose activities that encourage learners to examine AI-generated answers and work both with and without AI assistance.

In the present study, critical AI literacy is understood as the ability to assess the reliability of AI-generated answers, recognize the limitations, risks, and social implications of AI, and form independent judgments. This approach is consistent with UNESCO’s guidance. In its AI competency framework for teachers, UNESCO emphasizes understanding AI, using it responsibly, and integrating it into teaching practices (Miao and Cukurova, 2024). Similarly, its guidance on generative AI highlights the importance of a human-centred approach, in which technology supports educational objectives while maintaining human control (Miao and Holmes, 2023).

Despite the growing importance of AI literacy, questions remain about how it should be taught. Zhang et al. (2025), in a review of 17 literature reviews, found broad agreement on what AI literacy means, but identified gaps in how it is taught, how relevant skills are assessed, and how related policies are developed.

Similarly, Bandali et al. (2026), reviewing 25 empirical studies in higher education, found that AI literacy education is evolving to place greater emphasis on critical evaluation, ethics, and the social implications of technology, alongside technical knowledge. However, research in this field remains fragmented, highlighting the need for more coherent educational approaches and clearer links to relevant AI policies (Zhang et al., 2025; Bandali et al., 2026).

## 2.2 Educators’ Pedagogical Readiness and the Importance of Support

The development of AI literacy in higher education is closely linked to educators’ preparation and the conditions in which they work. Ayyoub et al. (2025), in a study conducted in Palestine involving 33 university educators in the qualitative phase and 538 in the quantitative phase, found that AI literacy is associated with educators’ abilities, previous technological experience, perceived usefulness and ease of use of the technology, as well as professional development and community support. These findings highlight the importance of both individual characteristics and the environment in which educators are expected to use AI.

The pedagogical dimension of readiness is also highlighted by Xia et al. (2024), who reviewed 32 empirical studies on the impact of generative AI on student assessment. The authors emphasize that educator training should cover the use of AI tools and also the development of digital skills and knowledge about assessment. They also point to the importance of educators’ perceptions of human assessment and AI-assisted assessment. Pedagogical readiness is not the same as technical familiarity. It also involves the ability to integrate technology appropriately into the educational process. The distinction between technological familiarity and pedagogical readiness forms the basis of the first research question (RQ1). The present study examines differences in educators’ levels of familiarity with generative AI, their perceived ability to critically evaluate AI-generated answers, and their self-reported readiness to guide students in their responsible use.

## 2.3 The Institutional and Regulatory Framework for AI in Higher Education

The responsible use of AI is not solely the responsibility of educators. It is also linked to the broader institutional environment, which establishes obligations, provides guidance, and offers opportunities for support. This environment is examined at European, national, and institutional levels.

### *2.3.1 European and International Level*

Regulation (EU) 2024/1689 on Artificial Intelligence (AI Act) establishes a common European framework for the development and use of AI systems. Article 4, which became applicable on 2 February 2025, addresses AI literacy among staff and other individuals who operate or use AI systems on behalf of providers and deployers.

This provision was amended by Regulation (EU) 2026/1744, published on 24 July 2026 and entered into force on 27 July 2026. Under the amended provision, providers and deployers are required to take measures that support the development of AI literacy, without being required to guarantee a specific level of knowledge or skills for everyone. These measures should take into account users’ technical knowledge, experience, education, and training, as well as the context in which AI systems are used and the individuals or groups affected by their use (European Parliament and Council of the European Union, 2024, 2026). The European Commission clarifies that a single training programme is not required for all organizations, as needs vary depending on how AI is used and the characteristics of its users (European Commission, 2025a). The Commission also provides examples of AI literacy practices in a continuously updated collection (European Commission, 2025b). These provisions address AI literacy at the organizational level and do not prescribe specific methods for university teaching or assessment.

Beyond AI literacy, the AI Act adopts a risk-based approach with direct implications for higher education. Under Article 6 and Annex III, certain AI applications in education, including systems used for admission decisions, the evaluation of learning outcomes, and the detection of prohibited behavior during examinations, may be classified as high-risk. Such systems are subject to specific requirements concerning risk management, transparency, accuracy, and human oversight. Furthermore, Article 5 prohibits the use of AI systems to infer emotions in educational institutions, except for medical or safety purposes (European Parliament and Council of the European Union, 2024). Together with the General Data Protection Regulation (GDPR) (European Parliament and Council of the European Union, 2016), these provisions establish legal safeguards that higher education institutions need to consider when selecting and deploying AI systems.

The Digital Education Action Plan 2021–2027 (European Commission, 2020) includes actions aimed at the responsible use of AI. As part of this initiative, the European Commission published ethical guidelines on the use of AI and data in teaching and learning in 2022 (European Commission, 2022). These guidelines were revised in 2026 to reflect the growing use of generative AI and the new regulatory environment (European Commission, 2026).

The revised guidelines identify five key ethical considerations: human dignity, fairness, trustworthiness, academic integrity, and justified choice. More specifically, they encourage educational institutions and educators to establish clear AI-use policies, ensure meaningful human oversight, protect personal data, address bias and inequalities in access, and provide ongoing professional development. Particular emphasis is placed on the critical evaluation of AI-generated outputs, transparency regarding the use of AI in student assignments, and the design of assessment practices that preserve the validity of learning assessment. The guidelines also recommend monitoring the educational impact of AI tools and ensuring that their use serves clearly defined pedagogical objectives. They provide guiding questions and practical scenarios to support educators and institutional leaders in making informed decisions about the selection, implementation, and evaluation of AI tools (European Commission, 2026). Although primarily intended for school education, these recommendations provide a relevant reference point for the development of institutional policies and educational practices in higher education.

At the international level, UNESCO supports the need for a human-centered approach to generative AI in education (Miao and Holmes, 2023). Its guidance emphasizes the protection of human agency, the development of educators’ competencies, the promotion of inclusion and equity, and the evaluation of the pedagogical and ethical suitability of AI tools. Specifically, for higher education, the OECD identifies five main policy areas: guidance on responsible use, shared approaches to compliance and tool procurement, development of generative AI capabilities, support for evidence gathering and pilot evaluations, and development of specialized applications (OECD, 2026). It also notes that the use of generative AI in universities is developing faster than institutional governance (OECD, 2026).

While the European regulatory framework establishes binding obligations and safeguards, European and international policy guidance provides non-binding educational and ethical recommendations. Higher education institutions must translate these into context-specific policies, professional development opportunities, and pedagogical practices

### *2.3.2 National Level (Greece)*

In 2024, the High-Level Advisory Committee on Artificial Intelligence published *A Blueprint for Greece’s AI Transformation*, outlining strategic priorities for AI across several sectors, including education and research. The document emphasizes skills development, human capital, and the strengthening of research and innovation. However, it provides strategic direction rather than a binding regulatory framework specifically governing the use of generative AI (GenAI) in university teaching and assessment (High-Level Advisory Committee on Artificial Intelligence, 2024).

At the legislative level, Law 5321/2026 (Government Gazette A’ 114/20.07.2026) establishes measures for implementing the European AI Act. Among other provisions, it designates competent supervisory authorities, regulates their cooperation, and provides for a register of AI systems used by public-sector bodies (Hellenic Republic, 2026a). The law primarily establishes a framework for implementing and supervising AI legislation rather than specifically regulating university teaching and assessment. In school education, Joint Ministerial Decision 55909/D6/2026 (Government Gazette B’ 2639/12.05.2026) sets out conditions for the use of AI systems, focusing on responsible use, personal data protection, and teacher training. It provides for voluntary use and restrictions during written examinations, while permitting explicitly authorized use under controlled conditions. However, its scope is limited to school education and does not extend to higher education institutions (Hellenic Republic, 2026b).

In higher education, the institutional autonomy of Greek public universities is established under Article 16 of the Greek Constitution and Law 4957/2022 (Hellenic Republic, 2019, 2022). Within this broader governance framework, universities can develop internal policies and guidelines in accordance with national and European legislation. The available sources do not indicate the existence of an equivalent, unified national framework specifically governing the use of GenAI in university teaching and student assessment. Against this background, the development of institutional policies and guidelines assumes particular importance.

### ***2.3.3 Institutional Level***

In Greece, the need for common guidelines on the use of GenAI in higher education has been discussed by the Conference of Rectors, while some universities have begun developing their own policies and practices (Alfavita Newsroom, 2026; efsyn.gr, 2026).

An indication of the situation in Greek higher education comes from a survey involving 15 Greek higher education institutions, the findings of which were presented at the Conference of Vice-Rectors for Digital Governance in January 2026. According to the findings reported by the Greek public broadcaster ERT (Manoli, 2026), none of the participating institutions had an approved AI strategy or action plan at that time, while 12 were in the planning stage. Furthermore, none had adopted a comprehensive regulatory framework for AI use, and only three had designated a body or role responsible for AI-related matters. Although these findings are limited to the participating institutions and the period of data collection, they suggest that institutional AI governance was still developing.

Internationally, the development of university-level AI policies also varies considerably. Parker et al. (2025), examining publicly available policies across 343 highly ranked universities in Australia, Canada, China, the United Kingdom, and the United States, found that 52% delegated decisions regarding AI use in individual courses to educators, while 39% did not provide an explicit rationale for their policies. Furthermore, 47% did not provide publicly accessible guidance specifically directed at teaching staff. These findings suggest that the existence of institutional policies does not necessarily ensure adequate guidance for educators.

The need for comprehensive institutional AI governance is addressed by Crompton et al. (2026) in an international Delphi study involving experts from 22 countries or regions across six continents. Notably, 88% of the 35 experts supported a combination of formal policies and flexible guidelines. The authors propose a framework encompassing eight key areas: academic integrity, ethical and responsible use, privacy and data protection, equitable access, GenAI literacy, integration strategy, human oversight and accountability, and institutional support and infrastructure. They also identify six processes for maintaining the relevance of institutional policies: establishing a governance committee, regularly reviewing policies, providing ongoing professional development, communicating with stakeholders, assessing the impact of GenAI, and monitoring external developments.

Taken together, these findings suggest that effective institutional governance of GenAI extends beyond establishing rules to include clear policy communication, educator engagement, professional development, and institutional support (Parker et al., 2025; Crompton et al., 2026). In the Greek context, limited awareness among educators may therefore reflect both the extent to which institutional policies have been developed and the effectiveness of their communication to the academic community.

Against this background, the second research question (RQ2) examines university educators’ self-reported awareness of institutional, national, and European AI policies, their perceptions of policy clarity, and the institutional measures they consider most important for supporting responsible GenAI use.

## 2.4 From Policy Awareness to Educational Practice

The existence of institutional AI policies does not guarantee educators’ awareness or implementation of them. Research identifies differences in policy clarity, institutional support, and implementation (Parker et al., 2025; OECD, 2026), gaps between AI literacy education and related policies (Bandali et al., 2026), and the need for continuous policy communication and revision (Crompton et al., 2026).

The relationship between policies and educational practice is not necessarily unidirectional. Institutional guidelines can inform teaching and assessment practices, while educators may independently adapt their practices in response to students’ use of AI.

The third research question (RQ3) examines differences in reported teaching and assessment changes according to the perceived existence of an institutional AI policy. The comparison is descriptive and does not establish actual policy existence, implementation, or causal effects on educational practices.

## 2.5 Generative AI and Changes in Teaching and Assessment

The spread of generative AI creates new challenges for assessing learning in higher education. The ability to generate texts, assignments, and solutions with AI assistance makes it more difficult to determine whether a final piece of work reflects a student’s actual knowledge and individual effort. This raises the question of whether traditional assessment methods remain sufficient or need to be adapted.

Xia et al. (2024), in a review of 32 empirical studies, highlight the need to redesign assessment to strengthen self-regulated learning, responsible student engagement, and academic integrity. Similarly, Weng et al. (2024), reviewing 34 studies, identify different approaches to assessment, ranging from traditional methods to those that integrate generative AI. They also emphasize the importance of broader learning outcomes, such as professional skills and lifelong learning.

Changes in teaching and assessment can follow two complementary directions. The first focuses on protecting academic integrity and making students’ individual contributions more visible, for example through oral presentations and defense of assignments or activities requiring students to provide their own supporting evidence. The second involves using AI itself as part of the learning process. In this case, students may be asked to verify AI-generated information, identify errors, compare answers with reliable sources, and justify their choices. Assessment therefore encompasses both the outcome and the processes through which students acquire, process, and apply knowledge.

In this context, the fourth research question (RQ4) examines which changes in teaching and assessment educators report having already implemented or planning to implement, and to what extent these changes include activities involving the critical evaluation of AI-generated answers. The distinction between implemented and planned practices is important, as intentions do not provide evidence of actual implementation. Furthermore, the study records participants’ self-reports and does not evaluate the effectiveness of these practices.

## 2.6 Inclusive AI Literacy and Educational Inequalities

The use of generative AI in higher education offers new learning opportunities, but it may also create or reinforce educational inequalities. Not all students have equal access to AI tools, nor do they have the same knowledge, skills, and resources to use them effectively.

Research shows that digital inequalities are not limited to access to technology but also concern how technology is used and the benefits gained from it. Scheerder et al. (2017), in a systematic review, highlight the importance of differences in digital skills, patterns of use, and outcomes. In the context of generative AI, Beckman et al. (2025) point to the risk of a new digital divide among university students, referred to as the "GenAI divide". Similarly, Zipf et al. (2025) examine equity issues in the use of generative AI, drawing on a theoretical framework that links inequalities to access, the use of information, and educational conditions.

Addressing these inequalities requires educational practices that take students’ different needs into account. The principles of Universal Design for Learning (UDL) emphasize providing different ways of engaging in learning, presenting information, and expressing knowledge (CAST, 2018). These principles can provide a basis for designing inclusive AI-based activities that consider students’ different needs, skills, and levels of access.

In the present study, inclusive AI literacy is used as an approach that connects the responsible use of technology with the creation of equal learning opportunities. For university educators, this means considering accessibility, the potential cost of AI tools, different educational needs, and inequalities in digital skills. This approach is consistent with UNESCO’s human-centred AI competency framework for teachers (Miao and Cukurova, 2024).

The fifth research question (RQ5) examines the role of critical thinking, responsible AI use, and equal access in the risks, challenges, and educational and institutional priorities reported by educators. This investigation is based on different types of questions that capture participants’ perceptions of these issues. These questions do not form a single measurement scale and do not allow conclusions to be drawn about actual educational inequalities among students.

# 3 Methodology

## 3.1 Research Design

The present study used a cross-sectional survey design, conducted through an online questionnaire, to explore the perceptions, experiences, practices, and needs of academic and teaching staff regarding the integration of generative artificial intelligence (GenAI) in higher education. A cross-sectional design was chosen because it allows researchers to capture characteristics, attitudes, and practices at a specific point in time and is widely used in educational and social research (Cohen et al., 2018; Kelley et al., 2003).

The study was primarily quantitative, with a supplementary qualitative component based on two open-ended questions. All data were collected at the same time using the same research instrument. The closed-ended questions provided descriptive information about participants’ perceptions and practices, while the open-ended questions offered additional insights into their concerns, experiences, and proposed measures. This approach made use of the complementary nature of different types of data without constituting a fully developed mixed-methods research design (Creswell and Plano Clark, 2018; Fetters et al., 2013).

Data were collected between 1 and 15 July 2026. The study was exploratory and descriptive in nature. It did not aim to test causal relationships or objectively measure participants’ skills. Instead, it sought to document their self-reported perceptions and practices and explore differences in technological familiarity, pedagogical readiness, awareness of institutional policies, and educational practices.

## 3.2 Participants, Data Collection, and Ethical Considerations

The target population consisted of academic and teaching staff at Greek higher education institutions (HEIs), regardless of academic discipline, academic rank, or teaching experience.

The study was conducted by the Safer Internet Center of the Institute of Computer Science, Foundation for Research and Technology – Hellas (FORTH), a research organization that works closely with the higher education sector. Prior to data collection, the questionnaire was reviewed and formally approved by FORTH’s Data Protection Officer (DPO) and subsequently by the FORTH Board of Directors at its meeting on 19 June 2026 (Minutes No. 582/49-7/19.06.2026).

Approximately 730 invitations to participate were sent by email, using publicly available professional email addresses obtained from the official websites of Greek HEIs, without deliberately restricting recruitment to specific academic disciplines or ranks. This recruitment approach yielded a diverse sample of academics across disciplines, academic ranks, and institutions. The invitation email identified the organization conducting the study, outlined its purpose and institutional approval, explained the voluntary and anonymous nature of participation and the intended use of the data, and informed prospective participants that the findings would be submitted to the Ministry of Education and shared with the administrations of Greek universities. It also included a link to the online questionnaire hosted on the European Commission’s EUSurvey platform. An online questionnaire was considered appropriate because it enabled the study to reach educators across institutions and geographical areas while facilitating standardized data collection and processing (Dillman et al., 2014).

Participation was voluntary, and no random selection procedure was employed. The sample is therefore classified as a non-probability voluntary response sample.

Participants were informed about the study before completing the questionnaire. No separate consent checkbox was included; voluntary completion and submission of the questionnaire were treated as an indication of consent. The questionnaire did not request direct personal identifiers, such as names or email addresses, and responses were analyzed and reported in aggregate form, without disclosing information that could identify individual participants. The decision not to collect direct personal identifiers is consistent with the principle of data minimization set out in Article 5(1)(c) of the General Data Protection Regulation (European Parliament and Council of the European Union, 2016).

A total of 208 submissions were received, all of which were included in the final dataset. The ratio of submissions to the estimated number of invitations was 28.5%. This figure is reported as an approximate submission-to-invitation ratio rather than an exact response rate, as neither the number of successfully delivered emails nor the number of unique recipients could be confirmed.

The Checklist for Reporting Results of Internet E-Surveys (CHERRIES; Eysenbach, 2004) was considered to support transparent reporting of the online survey. It was not possible to confirm whether a technical mechanism had been enabled to prevent multiple submissions by the same individual. Accordingly, the 208 submissions were treated as the complete set of available records, without claiming that the uniqueness of each response had been technically verified. Participants’ demographic and academic characteristics are presented in Section 4.1.

## 3.3 Questionnaire Development and Structure

The research instrument was developed specifically for the present study, with an emphasis on clear wording, relevance to the research objectives, and suitability for participants from different academic disciplines, following basic principles of questionnaire design (Artino et al., 2014; Dillman et al., 2014).

Before the main data collection, an informal pretest was conducted with colleagues to identify unclear wording, difficulties in understanding the questions, and problems with the response options. Based on their feedback, minor adjustments were made to the wording and presentation of the questions, without changing the main thematic areas. The pretest did not include standardized cognitive interviews or systematic validity testing and was primarily used as an initial check of clarity (Collins, 2003; Presser et al., 2004).

The questionnaire was organized around eight thematic areas: (1) demographic and academic characteristics, (2) use of digital tools and GenAI applications, (3) self-reported familiarity and critical evaluation, (4) pedagogical readiness and student use of AI, (5) educational opportunities, risks, and challenges, (6) institutional policies and regulatory guidance, (7) changes in teaching and assessment, and (8) training and support needs.

The questionnaire included single-choice questions, multiple-choice questions, and questions using five-point response scales. Agreement was measured using response options ranging from “Strongly disagree” to “Strongly agree”, while frequency of use was measured using corresponding graded response options. For most multiple-choice questions, participants could select up to three answers. This limit required participants to prioritize their choices: the percentages reflect the priority given to each option relative to the others, rather than its overall prevalence. No selection limit was applied to the question about support mechanisms.

The questionnaire ended with two open-ended questions. The first explored how meaningful academic knowledge could be protected in an environment where students have access to generative AI tools. The second asked participants to identify the change in teaching, assessment, or HEI policy they considered most necessary for the future.

## 3.4 Quantitative Data Analysis and Integration of Findings

Quantitative data were processed using Microsoft Excel and analyzed through descriptive statistics, in line with the exploratory nature of the study and the types of variables examined. Frequencies and percentages are appropriate for survey research aimed at describing the distribution of attitudes, practices, and experiences (Kelley et al., 2003).

Absolute and relative frequencies were calculated for categorical variables. For questions using five-point scales, the distribution of responses across individual categories was examined. Where a more concise presentation was needed, adjacent categories with a similar meaning, such as “Agree” and “Strongly agree”, were combined. These questions were treated as individual ordinal items rather than composite psychometric scales (Sullivan and Artino, 2013). For multiple-choice questions, the frequency of each option was calculated separately. Because participants could select more than one answer, the total percentage could exceed 100%.

For each variable, percentages were calculated using the number of available responses to the relevant question. For questions addressed to specific subgroups, the analysis was limited to those subgroups, and percentages were calculated based on participants who were eligible to answer and provided a response. No statistical imputation methods were used to replace missing values.

The analysis was organized around the five research questions (RQ1–RQ5), using descriptive presentation and comparison of percentages for each question. Comparisons across different questionnaire items were descriptive and took into account the content and response categories of each variable. Specifically, for RQ3, a descriptive cross-tabulation was used to compare the perceived existence of an institutional policy with educators’ reports of having made changes to teaching or assessment. The results were presented as absolute frequencies and percentages for each response category.

## 3.5 Qualitative Analysis and Integration of Findings

The two open-ended questions were incorporated into the questionnaire to provide additional insights into participants’ views on protecting meaningful academic learning and the future changes they considered necessary in teaching, assessment, and HEI policies. Their inclusion allowed participants to express perspectives, concerns, and recommendations that might not have been fully captured by the structured questionnaire items. The dataset contained 179 non-empty responses to each question, with a total of 180 respondents (86.5% of the sample) answering at least one of them.

The qualitative analysis followed an inductive approach, informed by the general principles of qualitative content analysis described by Elo and Kyngäs (2008). One member of the research team reviewed all written responses, identified recurring ideas and concerns, and organized them into broader thematic categories. Representative excerpts were selected to illustrate the main themes and reflect participants’ perspectives in the presentation of the findings. This process sought to identify salient issues emerging from the responses and to provide a deeper understanding of educators’ experiences, perceptions, and expectations regarding generative AI in higher education.

Quantitative and qualitative findings were presented separately in the Results section and subsequently integrated at the interpretive level through narrative linking in the Discussion (Fetters et al., 2013). Qualitative responses were used to contextualize the quantitative findings, without converting thematic categories into quantitative variables or incorporating them into statistical analyses.

## 3.6 Methodological Considerations and Limitations

Several methodological considerations should be taken into account when interpreting the findings, particularly in relation to the sampling strategy, the measurement instrument, the analytical approach, and the evolving regulatory context in which the study was conducted.

The non-probability voluntary response sampling approach may have introduced self-selection bias, as educators with greater interest in, familiarity with, or concerns about generative AI may have been more inclined to participate. Furthermore, recruitment through publicly available professional email addresses may have resulted in unequal coverage of the target population. Although the study captured perspectives from educators across different academic disciplines, ranks, and institutions, this diversity does not establish statistical representativeness. Consequently, the findings cannot be statistically generalized to the entire population of educators at Greek HEIs (Bethlehem, 2010).

A further consideration concerns the self-reported nature of the data. Participants’ responses reflect their own perceptions, experiences, and assessments rather than objectively measured competencies or independently verified teaching practices. Such responses may be influenced by social desirability bias and subjective assessments of personal competence (Podsakoff et al., 2003). Moreover, the questionnaire was developed specifically to address the objectives of the present study and did not undergo comprehensive psychometric validation. Although the informal pretest contributed to improving the clarity of the questionnaire items, it did not constitute a systematic assessment of the instrument’s validity and reliability (Artino et al., 2014).

The cross-sectional and predominantly descriptive design also defines the scope of the conclusions that can be drawn. The study provides a snapshot of educators’ perceptions and reported practices during a specific period but does not allow changes over time to be examined or causal relationships to be established. Furthermore, descriptive comparisons were not accompanied by inferential statistical testing or analyses adjusting for potential confounding factors. Accordingly, observed differences should be interpreted as descriptive patterns that may inform future research rather than as evidence of statistically established relationships.

The qualitative component was subject to additional methodological constraints. The written responses were relatively brief, and the survey format did not allow follow-up questions or further clarification of participants’ statements. The thematic review was conducted by a single researcher without a systematic coding record or independent review of the resulting thematic categories. These factors limit the analytical depth and reproducibility of the qualitative component. Consequently, the qualitative findings should be interpreted as supplementary contextual evidence rather than as a quantitative representation of the prevalence of specific themes within the sample.

The temporal and regulatory context of the study is particularly relevant given the rapid development of AI governance. Data collection was completed before the publication of Law 5321/2026 on 20 July 2026 (Hellenic Republic, 2026a) and Regulation (EU) 2026/1744 on 24 July 2026 (European Parliament and

Council of the European Union, 2026). Participants’ reported awareness of institutional policies and perceptions of the regulatory environment should therefore be interpreted in relation to the framework in place at the time of data collection, rather than as an assessment of their knowledge of subsequent regulatory developments.

# 4 Results

## 4.1 Participant Characteristics

The final sample included 208 submissions. Of the participants, 111 identified as men (53.4%), 94 as women (45.2%), two preferred not to answer, and one selected a different gender category. The largest age group was 51–60 years (50.5%), followed by 41–50 years (28.4%), 61 years and older (15.4%), and 30–40 years (5.8%).

Regarding academic position, 36.1% identified as professors, 28.4% as assistant professors, 19.7% as associate professors, 12.5% as members of specialized teaching, laboratory, or technical staff, and 3.4% reported another position. A total of 45.4% reported having more than 20 years of teaching experience.

Regarding academic discipline, 21.2% of participants reported Computer Science and Data Science, 15.9% Humanities, 13.5% Natural Sciences, 12.5% Engineering and Technology, 12% Social Sciences, and 11.5% Health Sciences/Medicine. Participants could select more than one academic discipline for this question. Participant characteristics are summarized in **Table 1**.

**Table 1. Characteristics of survey respondents.**[3]

| Characteristic | n (%) |
| --- | --- |
| **Gender** | |
| Male | 111 (53.4) |
| Female | 94 (45.2) |
| Prefer not to answer | 2 (1.0) |
| Other | 1 (0.5) |
| **Age group** | |
| 30–40 years | 12 (5.8) |
| 41–50 years | 59 (28.4) |
| 51–60 years | 105 (50.5) |
| 61 years or older | 32 (15.4) |
| **Academic/teaching role** | |
| Professor | 75 (36.1) |
| Associate professor | 41 (19.7) |
| Assistant professor | 59 (28.4) |
| Special teaching/laboratory/technical staff | 26 (12.5) |
| Other | 7 (3.4) |
| **Teaching experience in higher education** | |
| 1–3 years | 15 (7.2) |
| 4–6 years | 20 (9.7) |
| 7–10 years | 29 (14.0) |
| 11–15 years | 24 (11.6) |
| 16–20 years | 25 (12.1) |
| More than 20 years | 94 (45.4) |
| **Academic discipline** | |
| Computer Science and Data Science | 44 (21.2) |
| Humanities | 33 (15.9) |
| Natural Sciences | 28 (13.5) |
| Engineering and Technology | 26 (12.5) |
| Social Sciences | 25 (12.0) |
| Health Sciences/Medicine | 24 (11.5) |
| Other disciplines | 28 (13.5) |

[3] Note. Percentages are calculated from valid responses within each characteristic (N = 208 except teaching experience, n = 207).

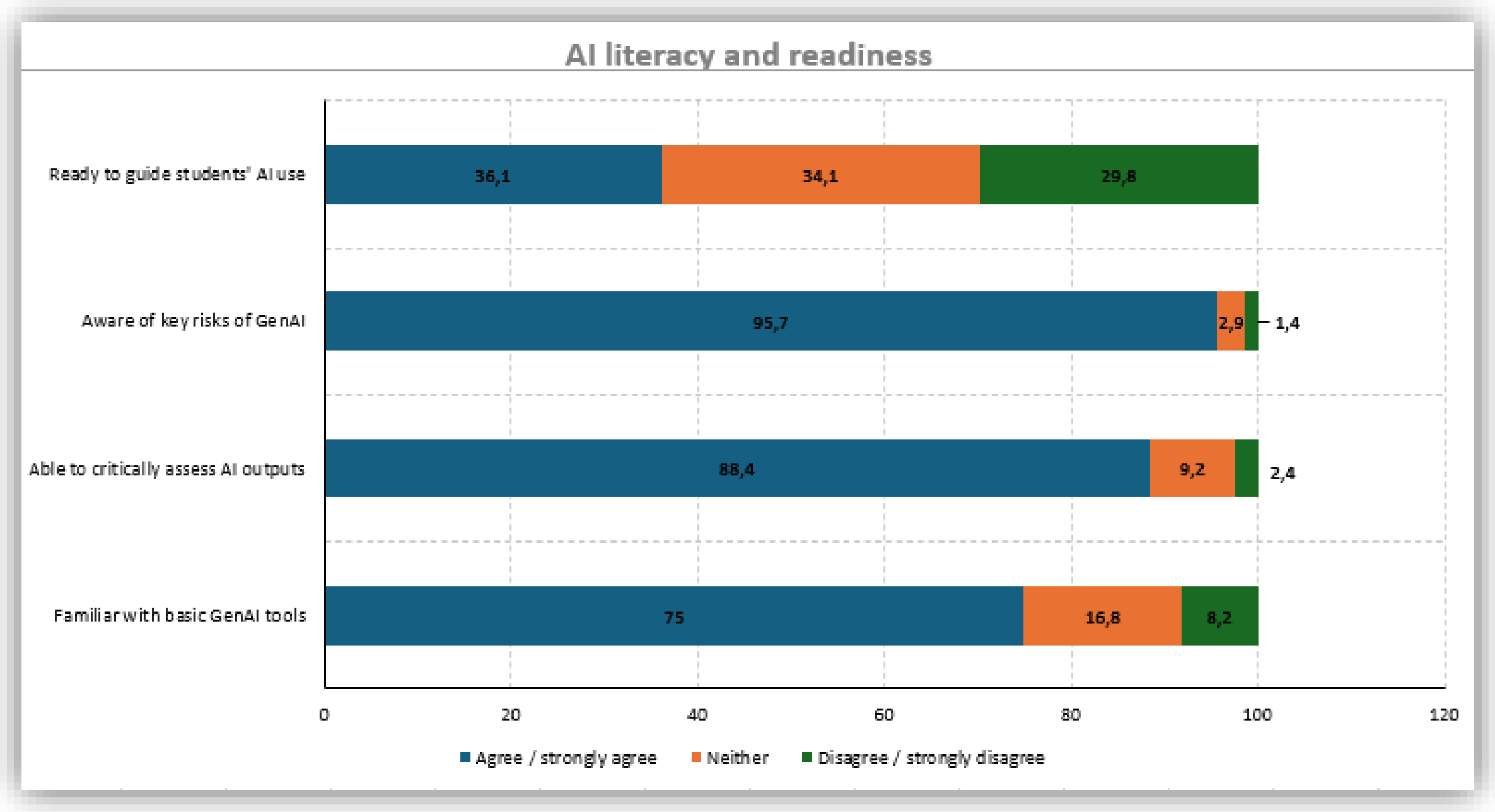

**Figure 1. Self-reported AI literacy and pedagogical readiness.[4]**

## 4.2 Self-Reported Familiarity, Critical Evaluation, and Pedagogical Readiness (RQ1)

A total of 75% of participants reported basic familiarity with the use of generative AI (GenAI) tools. In addition, 88.4% positively assessed their ability to critically evaluate the accuracy of AI-generated answers, while 95.7% reported being aware of the main risks associated with these tools. In contrast, only 36.1% reported feeling ready to guide students in using such tools, while 29.8% felt unprepared and 34.1% expressed a neutral view. The distribution of self-reported AI literacy and readiness is presented in **Figure 1**.

A total of 32.2% of participants reported using GenAI extensively in their teaching, while 56% expressed interest in using it for educational purposes but also indicated a need to further develop their knowledge or skills. In addition, 89.9% believed that students use AI tools for assignments or studying.

Among the reported uses, the most common was language editing or translation (51.4%), followed by organizing or summarizing academic literature (35.1%), preparing educational materials (32.7%), creating exercises and examples (31.2%), designing assignments or assessments (21.6%), and providing feedback to students (11.1%).

[4] Note. Responses were collected using five-point agreement scales and grouped into three categories. Percentages are based on valid responses for each item. n=207 for critical evaluation, otherwise n=208.

## 4.3 Institutional Policies and Support Priorities (RQ2)

Only 12% of participants reported that their institution had a policy or guidelines on the use of generative AI (GenAI). In contrast, 48.1% reported that no such policy existed, while 39.9% did not know whether one was in place. Among those who reported the existence of a policy, 40% considered the rules clear, 20% considered them unclear, and the remaining 40% were unsure about their clarity.

Regarding awareness of national and European AI policies, 27.4% reported being not at all informed, 31.3% reported being slightly informed, and 14.9% reported being fairly or very well informed. Respondents’ awareness of institutional and broader AI policies is summarized in **Figure 2**.

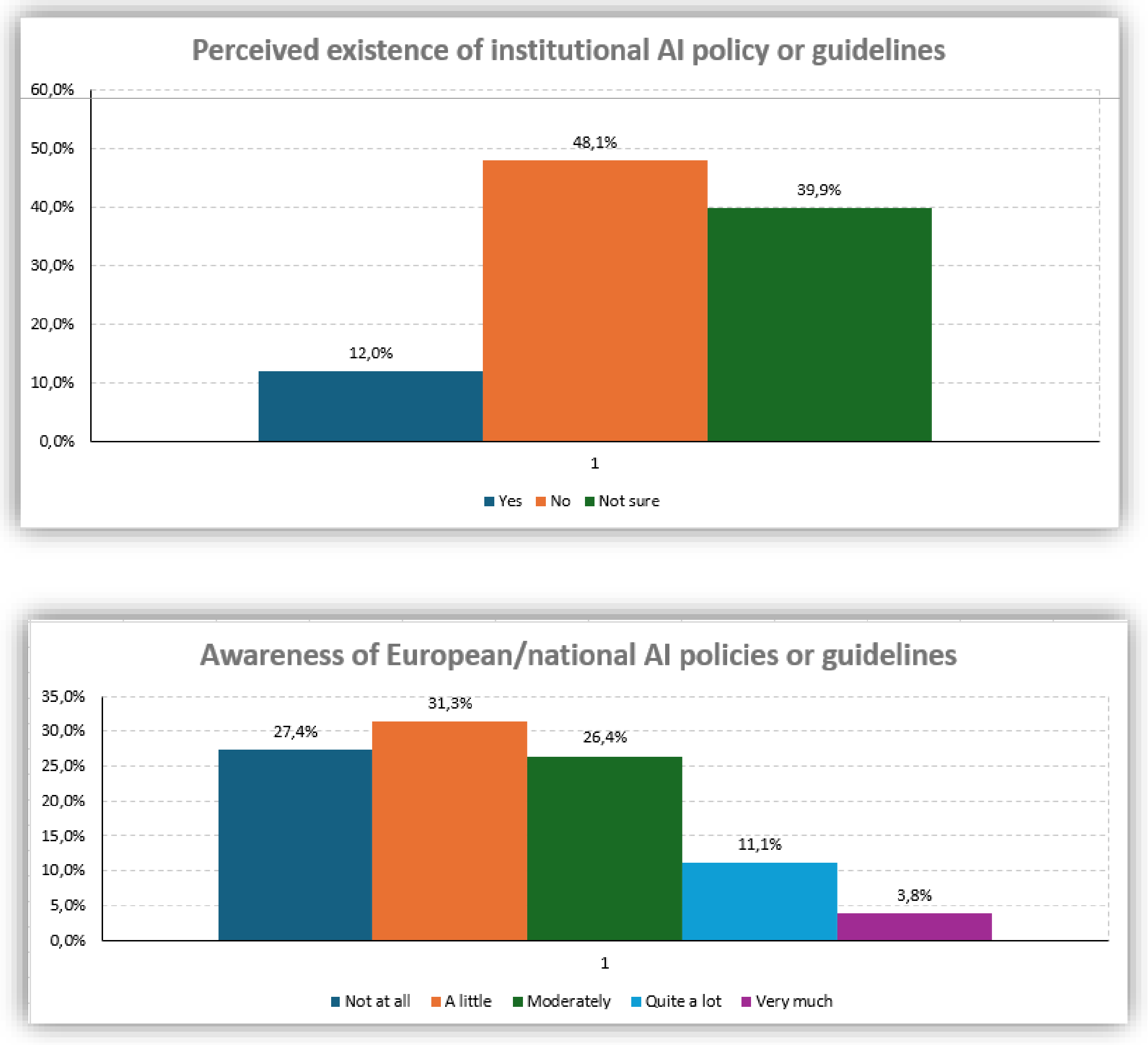

**Figure 2. Awareness of institutional, national, and European AI policies.**[5]

[5] Note. Percentages are based on 208 valid responses (N = 208). Institutional policy status reflects respondents’ perceptions and was not independently verified.

When asked what an institutional AI policy should include, participants gave the highest priority to academic integrity (64.4%) and rules for AI use in student assignments (56.3%). This was followed by requirements to disclose AI use (36.1%), while considerably fewer selected equal student access to AI tools (7.7%). The full distribution of policy priorities is provided in **Figure 3**.

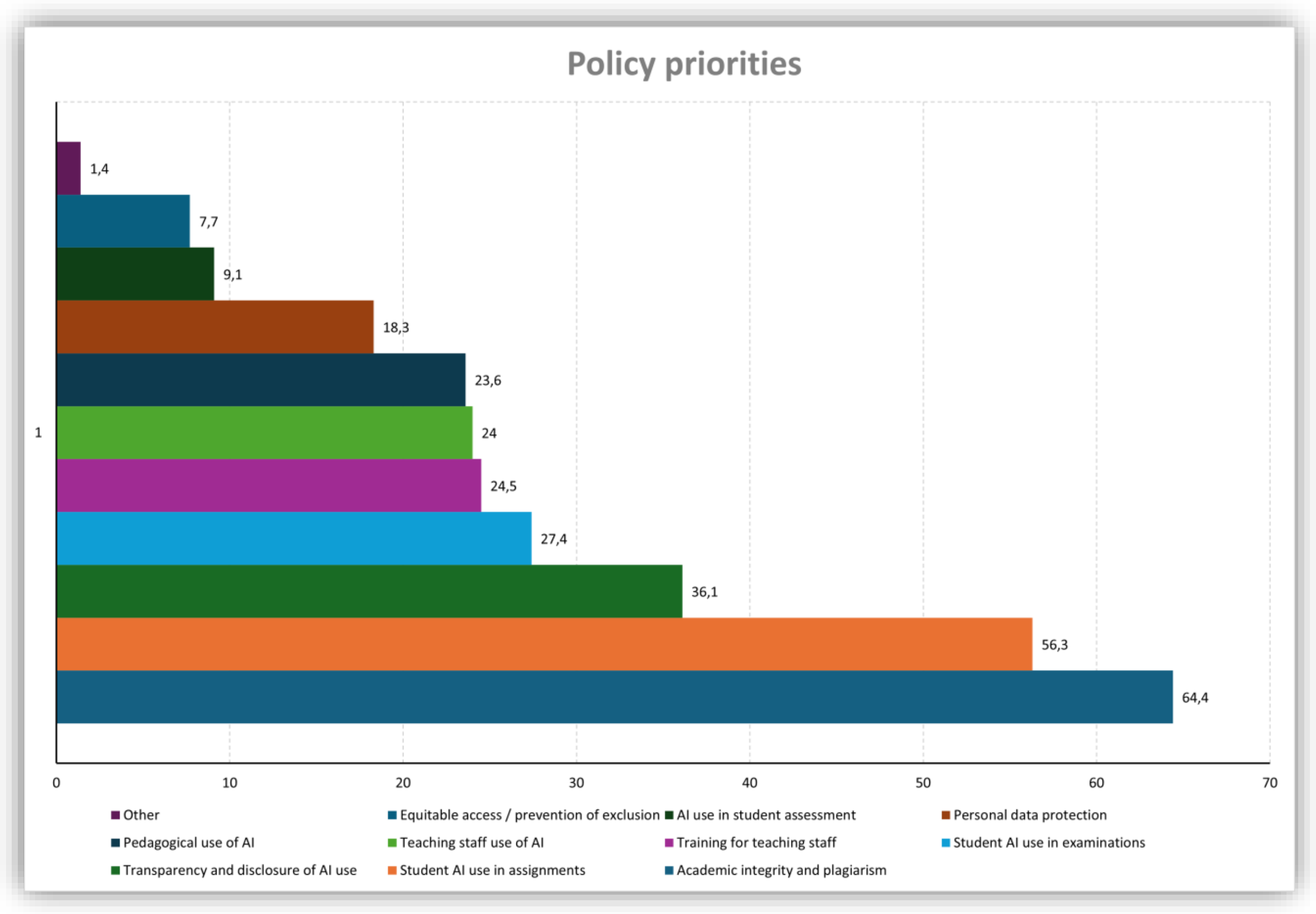

**Figure 3. Areas prioritized for AI guidance.**[6]

The main challenges reported by participants were identifying AI-generated assignments (52.9%), the lack of clear rules (49.0%), and the risk of inaccurate or misleading AI-generated answers (47.1%). In addition, 23.6% expressed concerns about unequal student access to AI tools or differences in students’ ability to use them.

Regarding educators’ support needs, the greatest emphasis was placed on academic integrity (61.4%), ethics (43.5%), student assessment (39.1%), and course design (38.2%). The most frequently selected forms of support were the establishment of an advisory group (44.7%), the exchange of experiences and good practices among educators (38.9%), the establishment of an ethics committee (38%), the provision of ready-to-use templates for disclosing AI use (30.3%), and the creation of a collection of practical examples (29.3%).

[6] Note. Respondents could select up to three areas (N = 208). Percentages refer to respondents selecting each area and therefore do not sum to 100%.

The question regarding the need for a clearer institutional policy was also answered by participants for whom it was not intended. Therefore, the analysis was restricted to participants who had previously reported the existence of an institutional AI policy and who provided a response to this question. Of the 25 participants who reported the existence of such a policy (12% of the total sample), 23 answered this question. Among them, 82.6% (19 out of 23) considered it necessary to establish clearer rules for AI use.

## 4.4 Perceived Existence of an Institutional Policy and Reported Changes (RQ3)

To examine whether the existence of an institutional policy is associated with changes in teaching and assessment, participants’ responses were compared based on whether they believed such a policy existed at their university. As shown in **Figure 4**, among those who reported that a policy existed (12%), 68% stated that they had made changes to their teaching or assessment practices. The corresponding percentage was 72% among those who reported that no policy existed and 56.6% among those who did not know whether a policy was in place. These findings show differences between the three groups but do not establish a causal relationship between the existence of an institutional policy and changes in educational practices.

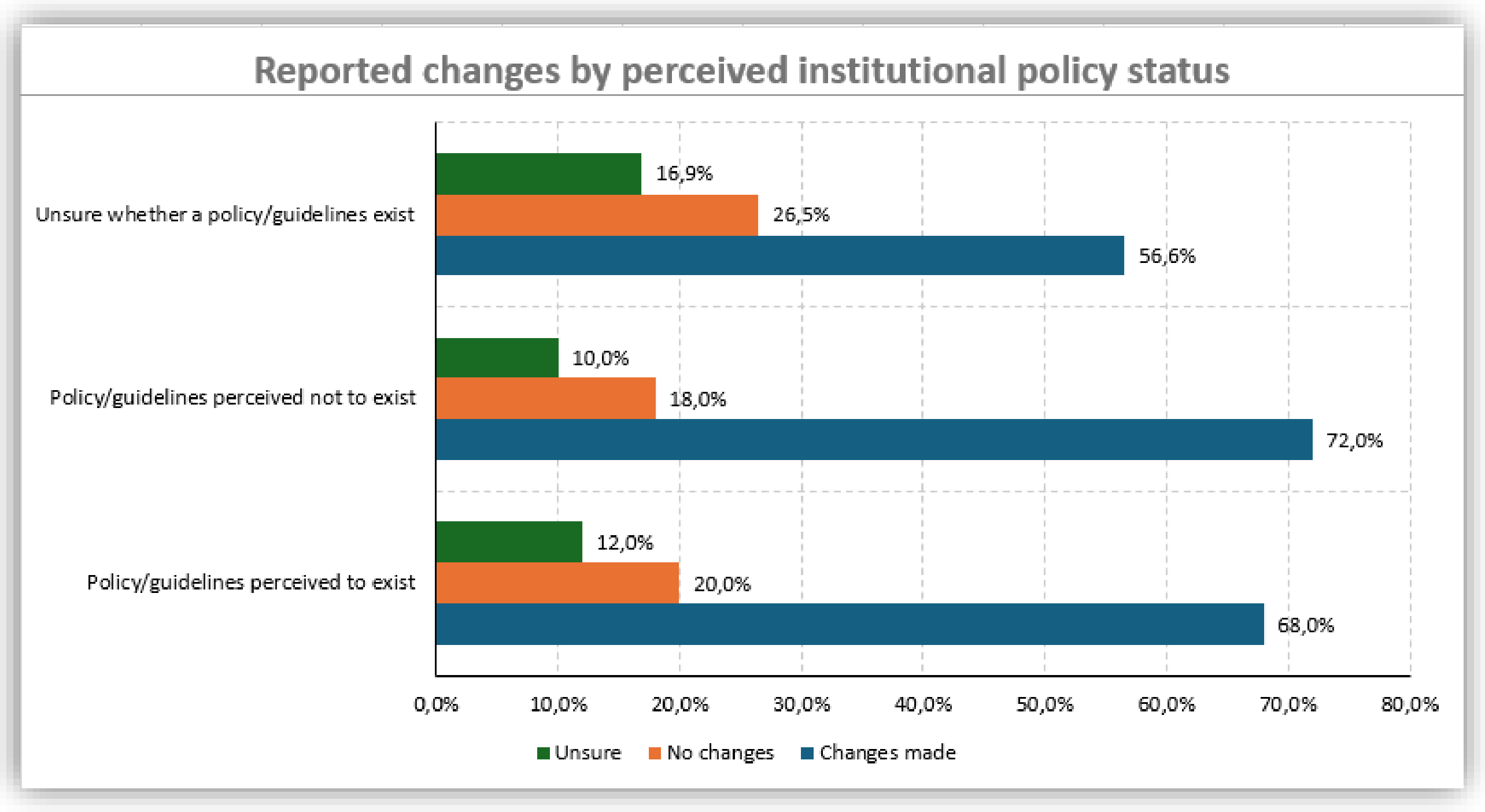

**Figure 4. Teaching and assessment changes by perceived institutional AI policy status.**[7]

[7] Note. Reported changes in teaching and assessment practices by perceived institutional AI policy status. Percentages are calculated within each perceived policy status group ($n = 25$, $n = 100$, and $n = 83$, respectively). Policy status and educational changes are self-reported. The findings are descriptive and do not establish a causal relationship.

## 4.5 Implemented and Planned Changes in Teaching and Assessment (RQ4)

As shown in **Figure 5**, a total of 65.4% of participants reported that they had already made changes to their teaching or assessment practices as a result of the use of generative AI, while 21.6% had not made any changes and 13% were unsure.

Among those who had implemented changes, the most common practice was redesigning assignments to place greater emphasis on students’ own analysis (69.9%). This was followed by introducing oral presentations or defenses of assignments (51.5%), providing clear guidelines on the use of AI (36.8%), and requiring students to disclose their use of AI (30.9%).

Less frequently reported practices included limiting traditional assignments that lacked sufficient supporting documentation (25.7%), introducing intermediate deliverables (22.8%), and revising grading criteria (19.1%). The least frequently reported practice was incorporating activities in which students are asked to critically evaluate AI-generated responses (14.7%).

Among participants who had not made changes to their teaching or assessment practices, 35.6% reported that they were considering making changes, 48.9% were not considering doing so, and 15.6% were unsure.

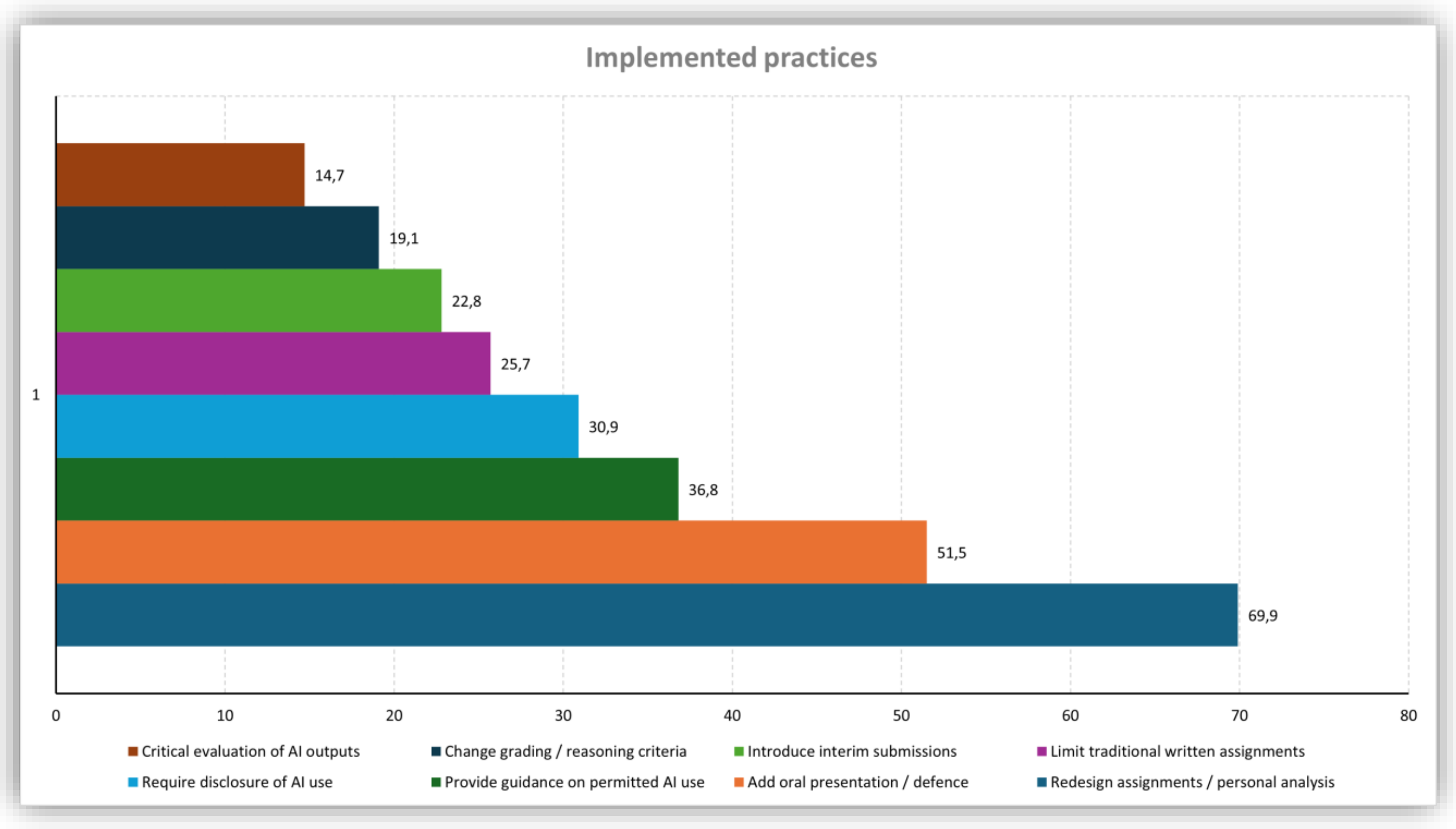

**Figure 5. Reported changes in teaching and assessment practices.**[8]

A separate question, open to all participants regardless of whether they had already made changes, explored possible adaptations in the near future. The most frequently selected options were increasing the use of oral presentations (46.6%) and redesigning assignments (38.3%). These were followed by requiring students to disclose their use of AI (31.6%), providing clearer guidelines (29.1%), changing grading criteria (25.7%), and introducing activities involving the critical evaluation of AI-generated answers (24.3%). The complete distribution of planned changes is shown in **Figure 6**.

[8] Note. Implemented practices are reported among respondents who had already made changes (n = 136).

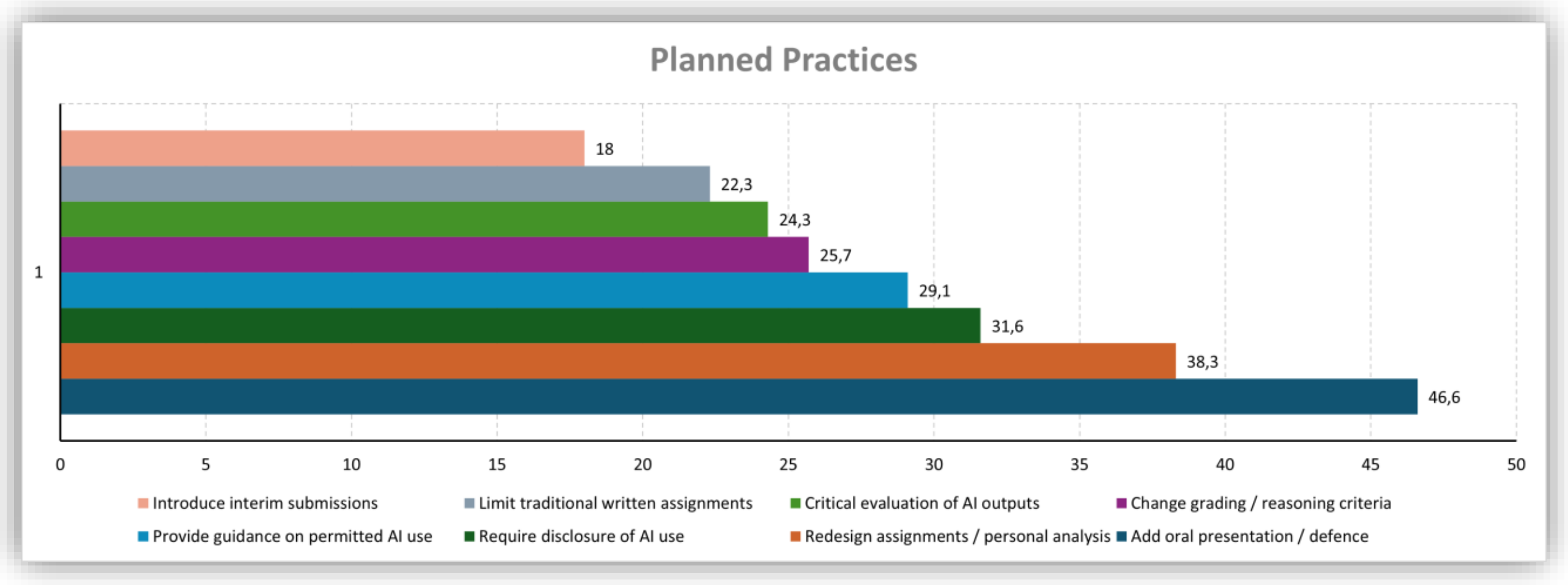

**Figure 6. Planned educational changes.**[9]

## 4.6 Critical Thinking, Responsible Use, and Equal Access (RQ5)

Many participants viewed generative AI as a useful tool for teaching (82.2%), while 74.3% believed that it offers opportunities to reconsider the learning process. At the same time, 81.6% recognized that its use poses challenges to academic integrity.

The most frequently reported educational opportunities were the development of new forms of teaching and assessment (46.1%), the creation of interactive learning activities (44.2%), and support to produce educational materials (38.8%). Smaller percentages of participants identified the promotion of critical thinking (31.1%), personalized student support (26.7%), and improved access to knowledge (22.3%) as opportunities.

Regarding risks, the main concerns were reduced individual effort among students (74.0%) and the weakening of their critical thinking skills (69.7%). These were followed by the risk of plagiarism (54.8%), superficial learning (35.1%), and increased inequalities (6.7%). These percentages reflect educators’ concerns rather than observed negative consequences of AI use.

The main requirements identified for the responsible integration of AI in higher education were training students in its critical use (91.3%) and establishing a clear institutional policy (90.3%). High levels of agreement were also reported for providing examples of good practices (85.0%), training teaching staff (80.1%), redesigning assessment methods (79.4%), and providing access to safe AI tools (78.2%). Integrating AI literacy into all study programmes received agreement from 68.4% of participants.

Equal access to AI was selected as an institutional policy priority by 7.7% of participants. At the same time, 23.6% identified unequal student access to AI tools or differences in students’ ability to use them as a challenge, while 22.3% believed that AI could help improve access to knowledge. These results are summarized in **Error! Reference source not found.**.

[9] Note. Multiple-response question asked of all respondents; 206 valid responses (n = 206). Percentages may sum to more than 100%.

**Table 2. Selected indicators of critical AI use and equitable access.**[10]

| Dimension | Indicator | n/N | % |
| --- | --- | --- | --- |
| Risk | Weakening of students’ critical thinking | 145/208 | 69.7 |
| Opportunity | Strengthening critical thinking by evaluating and comparing AI outputs | 64/206 | 31.1 |
| Required action | Training students in critical AI use | 189/207 | 91.3 |
| Challenge | Unequal student access or differences in ability to use AI tools | 49/208 | 23.6 |
| Policy priority | Equitable access to AI tools and prevention of exclusion | 16/208 | 7.7 |
| Opportunity | Improved access to knowledge and educational resources | 46/206 | 22.3 |

## 4.7 Supplementary Qualitative Exploration of Responses to Open-Ended Questions

A thematic review of the responses revealed both convergences and divergences in participants’ perceptions regarding the safeguarding of meaningful academic learning and the conditions for integrating generative AI into higher education.

In the first question, concerning the preservation of meaningful academic learning, a recurring theme was the need to shift the focus of assessment from the final output to the learning process itself. The ability to generate complete assignments using AI appears to raise concerns about the adequacy of traditional assessment methods in capturing students’ actual knowledge and individual contributions. Alternative approaches included the oral defense of assignments, staged assessment, active classroom participation, authentic problem-solving, and the documentation of students’ choices and reasoning. A common feature of these proposals was the emphasis on understanding and applying knowledge rather than merely reproducing information.

[10] Note. Indicators are drawn from distinct questionnaire items and response formats; they do not form a single scale. The risk, opportunity and policy-priority items were multiple-response selections. The required-action indicator combines “Agree” and “Strongly agree”. Each percentage uses the item-specific valid denominator.

Alongside these proposals, two complementary directions emerged from the responses: safeguarding students’ independent thinking and leveraging AI itself as a means of developing critical thinking skills. In the latter case, participants proposed activities requiring students to compare AI-generated responses, identify errors, verify information against scientific sources, and justify their acceptance, rejection, or modification of the proposed solutions. Particularly noteworthy were references to the acquisition of foundational knowledge within each discipline prior to engaging with AI, highlighting disciplinary expertise as a prerequisite for its meaningful and critical use. However, views regarding the desirable extent of AI integration were not homogeneous. Some participants advocated its active pedagogical integration, arguing that prohibition does not constitute an effective response to emerging challenges, while others proposed stricter monitoring mechanisms or restrictions on its use in specific learning and assessment activities. Concerns were also expressed regarding excessive reliance on technology and the potential erosion of students’ individual effort, creativity, and cognitive autonomy. The coexistence of these perspectives highlights differing understandings of how learning quality and academic integrity can best be safeguarded.

In the second question, concerning the changes considered necessary for the future, assessment redesign was linked to the need for broader institutional and pedagogical adaptation. Participants referred to the development of clear guidelines at both institutional and national levels, the establishment of boundaries for acceptable AI use, transparency regarding AI contributions to academic work, and systematic training for both teaching staff and students. Such training was approached not merely as a means of developing technical skills, but also as a way of fostering an understanding of AI’s limitations, reliability, ethical dimensions, and pedagogical applications. Furthermore, participants proposed integrating AI literacy into curricula and ensuring institutional access to reliable AI tools.

An additional dimension emerging from the open-ended responses concerned with the organizational and material conditions necessary for implementing the proposed changes. Participants pointed out that individualized assessment, oral examinations, systematic feedback, and increased interaction between teaching staff and students are difficult to implement under conditions of heavy teaching workloads, large student cohorts, and limited staffing resources. These observations extend the discussion beyond technological familiarity and regulatory frameworks, highlighting the importance of funding, adequate staffing, and institutional organizational support.

**Table 3** presents representative excerpts from the responses organized by thematic area. These excerpts are used to illustrate different views and concerns, without attempting to quantify how frequently each theme appeared.

**Table 3. Illustrative themes and translated excerpts from open-ended responses.[11]**

| Theme | Description | Illustrative excerpt (translated from Greek) |
| --- | --- | --- |
| **Assessment redesign** | Emphasis on learning processes, reasoning, and justified judgment. | “The necessary change is to redesign teaching and, above all, assessment, so that it does not focus exclusively on the final submission [...] but on the process through which it was produced.” |
| **Critical thinking and verification** | Evaluating, comparing, and justifying AI-generated outputs. | “Educational activities should require students to evaluate, compare, justify, and improve the results produced by AI.” |
| **Institutional policies** | Establishing clear, responsible rules for AI use. | “Establishing clear regulations and developing a comprehensive policy for the appropriate and responsible use of AI in higher education institutions.” |
| **Training** | Developing students’ and educators’ AI-related skills. | “Through training students and educators in the use of AI and establishing clear rules for its use.” |
| **Active participation** | Assessment of understanding through direct interaction. | “Assessment of understanding should be carried out through short quizzes and oral examinations.” |
| **Pedagogical integration** | Integrating AI tools into educational activities. | “Strengthening face-to-face education and incorporating [AI] tools as a structural element of education.” |
| **Transparency of use** | Disclosing how AI tools were used. | “Students should transparently disclose how they used AI.” |
| **Equitable access** | Ensuring fair access to AI tools and services. | “[A framework and rules] should ensure equal access to new AI tools and services.” |
| **Restrictions on use** | Proposals to restrict AI use in examinations and academic work. | “Banning [AI] in examinations, doctoral dissertations, master’s theses, etc.” |
| **Structural and organizational barriers** | Staffing, workload, class size, and institutional resources as conditions for implementing pedagogical and assessment reforms. | “However, this approach significantly increases the teaching workload, particularly in large classes with limited staff. Its feasibility depends as much on institutional support in terms of resources as on pedagogical willingness.” |
| **Policy and implementation** | Combining institutional guidance, resources, and assessment reform. | “Universities should provide students and staff with access to reliable tools and educational programmes on AI.” |

[11] Note. Excerpts are translated from the original Greek responses. Themes are illustrative and were not quantitatively coded.

# 5 Discussion

The findings reveal a misalignment between educators’ perceived AI competencies, pedagogical readiness, institutional policy awareness, and educational adaptation. Although changes in teaching and assessment are already underway, they appear to prioritize academic integrity over the systematic development of critical AI literacy and equitable participation

## 5.1 From Technological Familiarity to Pedagogical Readiness (RQ1)

The contrast between educators’ perceived ability to critically evaluate AI-generated outputs (88.4%) and their readiness to guide students in AI use (36.1%) highlights the distinction between perceived individual competence and pedagogical readiness.

This gap is particularly relevant given that 89.9% of participants believed that students use AI.

Using AI for personal or professional tasks differs from designing educational activities that promote critical thinking and learning. This distinction is consistent with the approaches of Long and Magerko (2020) and Ng et al. (2021), who emphasize that AI literacy extends beyond technical familiarity to include critical evaluation and ethical understanding. UNESCO’s AI competency framework for teachers emphasizes pedagogical integration and continuous professional development (Miao and Cukurova, 2024). The findings reflect educators’ self-perceptions rather than objectively assessed competencies.

Only 32.2% of participants reported extensive use of GenAI in teaching, while 56% expressed interest in its educational use but identified a need to develop additional knowledge and skills. Reported uses focused primarily on supportive tasks, such as language editing, literature organization, and the preparation of educational materials, rather than directly pedagogical activities, such as assignment design and student feedback. The need for further training is consistent with the findings of Ayyoub et al. (2025), who highlight the importance of professional development and support for university educators. The open-ended responses provide further insight into these professional development needs, highlighting the importance of training that extends beyond technical skills to address AI limitations, reliability, ethical implications, and pedagogical applications. Training should emphasize the practical integration of AI into teaching, the critical evaluation of AI-generated outputs, academic integrity, and the assessment of learning.

## 5.2 From the Existence of Policies to Awareness and Practical Application (RQ2)

Only 12% of participants reported the existence of an institutional AI policy, while 14.9% considered themselves fairly or very well informed about national and European AI policies. Limited awareness may reflect either the absence of institutional policies or insufficient communication of existing ones. This picture is consistent with findings from January 2026 involving 15 Greek HEIs, none of which had an approved AI strategy at that time (Manoli, 2026). International research emphasizes that institutional policies are not always accompanied by sufficient practical guidance and that communication with the academic community is essential to effective governance (Parker et al., 2025; Crompton et al., 2026; OECD, 2026).

Data collection preceded the publication of Law 5321/2026 and Regulation (EU) 2026/1744. The findings cannot establish educators’ awareness of these subsequent regulatory developments. European educational guidelines primarily address school education (European Commission, 2022, 2026), while the AI Act addresses AI literacy at the organizational level rather than prescribing teaching practices. Translating these principles into practical guidance remains an important responsibility of national authorities and higher education institutions.

Educators prioritized academic integrity, rules for AI use in student assignments, and disclosure requirements. Their preference for collective support mechanisms, including advisory groups, the exchange of good practices, and ethics committees, suggests a need for ongoing support rather than formal rules alone. This interpretation is consistent with the amended Article 4 of the AI Act, which emphasizes measures supporting AI literacy rather than guaranteeing a specific level of knowledge. The open-ended responses highlighted the need for explicit boundaries for acceptable AI use, transparency regarding AI contributions to academic work, and clear guidelines at both institutional and national levels.

Among respondents who reported the existence of an institutional policy and answered the relevant follow-up question, 82.6% considered clearer rules necessary. Despite the small size of this subgroup, the finding suggests that policy awareness alone does not ensure sufficient clarity or practical guidance.

## 5.3 From Policy to Practice: The Relationship Between Institutional Policies and Educational Changes (RQ3)

Changes in teaching and assessment were reported by 68% of participants who believed that an institutional AI policy existed, 72% of those who believed that no policy existed, and 56.6% of those who were unsure. Awareness of an institutional policy did not appear to be a prerequisite for educational adaptation within this sample. Educators may initiate changes in response to students’ use of AI independently of formal institutional guidance. These findings do not imply that institutional policies are unnecessary or that their absence encourages educational innovation.

The comparison is descriptive, institutional policy status was not independently verified, and differences between groups were not statistically tested. The timing of policy adoption relative to educational changes is also unknown.

The findings highlight the importance of connecting institutional guidance with pedagogical autonomy. Parker et al. (2025) report considerable variation in the responsibility assigned to educators for establishing AI-use rules. Crompton et al. (2026) emphasize the participation of the university community, ongoing policy communication, professional development, and the evaluation of implemented practices. The relationship between policy and practice can therefore be understood as a two-way process in which institutional policies guide educational practice, while educators’ experiences and initiatives inform policy development and revision. Educational adaptation and institutional governance may develop at different rates, highlighting the need for ongoing interaction between institutional authorities and the educational community.

## 5.4 From Assessment Reform to the Development of Critical Learning (RQ4)

Most participants (65.4%) had already modified their teaching or assessment practices, primarily through assignment redesign and oral presentations or oral defense of assignments. These adaptations reflect concerns about students’ individual contributions and the validity of traditional assessment methods. Xia et al. (2024) emphasize the importance of self-regulated learning, active engagement, and academic integrity, while Weng et al. (2024) highlight opportunities to integrate GenAI into learning and redefine the skills being assessed.

The open-ended responses illustrate a proposed shift from assessing the final output to assessing the learning process. Staged assessment, authentic problem-solving, oral defense, and the documentation of students’ reasoning were identified as ways of emphasizing understanding, individual contribution, and the application of knowledge.

A discrepancy emerges between the recognition of the importance of critical AI use and its integration into educational practice. Although 91.3% of participants considered training students in critical AI use necessary, only 14.7% of those who had implemented changes reported introducing activities involving the critical evaluation of AI-generated answers. Such activities also received relatively limited priority among planned adaptations (24.3% of respondents), compared with oral presentations and assignment redesign.

These patterns may reflect the priority given to immediate assessment concerns and the limited pedagogical readiness identified in RQ1. The qualitative responses illustrate potential directions for moving beyond integrity-oriented adaptations. Participants proposed activities requiring students to compare AI-generated answers, identify errors, verify information against scientific sources, and justify their judgments. Such practices could integrate critical AI literacy more explicitly into the learning process.

## 5.5 Opportunities and Risks, Critical Thinking, Inclusion, and Responsible Integration (RQ5)

Educators’ responses reveal a tension between the perceived educational opportunities offered by GenAI and concerns about its impact on academic integrity, individual effort, and independent thinking. The open-ended responses illustrate different approaches to addressing these concerns, ranging from active pedagogical integration to restrictions and stricter monitoring in specific learning and assessment contexts.

The weakening of critical thinking was identified as a risk by 69.7% of participants, while only 31.1% selected its promotion as an opportunity. Educators appear to view AI more frequently as a threat to critical thinking than as a means of developing it. This perspective contrasts with approaches that emphasize critical evaluation and collaboration with AI (Long and Magerko, 2020) and its potential to support rather than replace thinking (Vendrell and Johnston, 2026). It is also consistent with the limited implementation of critical AI evaluation activities identified in RQ4.

An additional insight emerging from the open-ended responses concerns the relationship between disciplinary knowledge and critical AI literacy. Some participants emphasized the importance of acquiring foundational knowledge within a discipline before engaging with AI tools. Subject-specific knowledge can enable students to assess the reliability of AI-generated information and exercise independent judgment. Critical AI literacy may therefore need to be developed alongside, rather than separately from, disciplinary learning.

Widespread support for student and educator training, clear institutional policies, assessment redesign, access to safe AI tools, and the integration of AI literacy into study programmes reflects a recognition of the need for a comprehensive approach to AI integration. These priorities are consistent with the institutional policy areas proposed by Crompton et al. (2026) and the OECD (2026).

Equitable access received comparatively limited attention. Although 23.6% of participants identified unequal access or differences in students’ ability to use AI as a challenge, only 7.7% selected equal access as an institutional policy priority. Given that participants were asked to prioritize their responses, these findings indicate the relative importance attributed to equitable access rather than an absence of concern about educational inequalities.

This finding differs from the literature, which highlights the multidimensional nature of digital inequalities, encompassing access, patterns of use, and educational outcomes (Scheerder et al., 2017), as well as the risk of an emerging GenAI divide (Beckman et al., 2025; Zipf et al., 2025). In the open-ended responses, equal access, when mentioned, appeared primarily as part of a broader framework of rules rather than as a distinct pedagogical objective. Ensuring equitable access to AI tools and opportunities to develop the necessary skills should constitute an explicit institutional policy priority rather than remain solely the responsibility of individual educators.

## 5.6 From Policy to Educational Practice

The combined findings suggest that translating AI policy into educational practice requires alignment between institutional governance, educators’ pedagogical competencies, and educational objectives. The development of appropriate policies and educator competencies is also emphasized in international and European guidance on the responsible and pedagogical use of AI (Miao and Holmes, 2023; Miao and Cukurova, 2024; European Commission, 2022).

The qualitative findings introduce an additional dimension concerning the organizational and material conditions under which educational reforms take place. Participants identified heavy teaching workloads, large student cohorts, and limited staffing resources as potential barriers to more individualized and interactive assessment practices, including oral examinations and systematic feedback. The feasibility of pedagogical change may depend not only on educators’ willingness and preparedness but also on the resources and organizational support provided by HEIs.

Effective institutional governance requires clear and practical guidelines, systematic policy communication, targeted pedagogical training, and adequate organizational support. These measures should facilitate educational adaptations that extend beyond academic integrity to promote critical AI literacy and equitable student participation.

The transition from AI policy to educational practice should therefore be understood as a regulatory, pedagogical, and organizational challenge.

# 6 Conclusions

The findings reveal a gap between educators’ perceived AI competencies and their pedagogical readiness, alongside limited awareness of institutional and regulatory frameworks. Educational adaptations are already taking place across all perceived institutional policy groups, suggesting that educational practice and institutional guidance do not necessarily develop at the same pace. These adaptations focus primarily on safeguarding academic integrity, with less emphasis on the systematic development of students’ critical AI literacy.

Equitable access emerges as an institutional priority requiring greater attention. Although educators recognize inequalities in access to AI tools and differences in students’ ability to use them, equitable access receives relatively limited attention as an institutional policy priority. Ensuring access to reliable AI tools and opportunities to develop the skills required for their effective and critical use should be an explicit institutional responsibility rather than depend solely on individual educators’ initiatives.

Addressing these challenges requires clear and practical institutional guidelines, effective policy communication, targeted pedagogical training, and adequate organizational support.

Professional development should focus on designing educational activities that promote independent thinking, the critical evaluation of AI-generated outputs, and meaningful learning. The feasibility of these practices should be considered in relation to institutional resources, staffing, teaching workloads, and class sizes. The transition from policy to educational practice should be understood as a regulatory, pedagogical, and organizational challenge. It requires a two-way approach in which institutional policies guide educational practice, while educators’ experiences, needs, and initiatives inform policy development and ongoing revision. Critical AI literacy and equitable student participation should constitute central principles of this process.

Future research could examine changes following recent regulatory developments, compare educators’ perceptions with actual institutional policies, and investigate differences across academic disciplines, ranks, and levels of teaching experience using appropriate statistical methods and controls. Qualitative interviews, classroom observations, students’ perspectives, and evaluations of educational interventions could provide a deeper understanding of the factors that facilitate or constrain responsible and inclusive AI integration in higher education.

# 7 Author Contributions

Katerina Psaroudaki performed the methodology, investigation, data curation, formal analysis, visualization, and writing of the original draft. Paraskevi Fragopoulou contributed to the conceptualization of the study, supervision, project administration, funding acquisition as well as reviewing and editing the final manuscript. Both authors reviewed and approved the final manuscript and contributed to its overall development.